\documentclass[aps,prd,onecolumn,preprintnumbers,
superscriptaddress,nofootinbib]{revtex4-2}
\usepackage{amsmath,amssymb,graphicx,booktabs,array}
\usepackage{xcolor}
\newcommand{\Vfiveedit}[1]{\textcolor{red}{#1}}

\newcommand{\JNU}{Department of Physics,
    College of Physics and Optoelectronic Engineering,\\
    Jinan University, Guangzhou 510632, P.R. China}

\newcommand{\GDKeyLab}{Guangdong Provincial Key Laboratory
    of Micro-nano Optical Precision Fabrication Technologies
    and Applications, \\
    Jinan University,
    Guangzhou 510632, P.R. China}    

\usepackage{booktabs}
\usepackage{array}
\usepackage{tikz-feynman}

\graphicspath{{fig/}}

\begin{document}
\title{\boldmath Toward Hadron Bootstrap: \\
Dispersive Inverse Reconstruction of the Light Vector-Meson Nonet}

\author{Yi Li}
\affiliation{\JNU}

\author{Fanrong Xu}
\email{fanrongxu@jnu.edu.cn}
\affiliation{\JNU}
\affiliation{\GDKeyLab}

\author{Shuge Zeng}
\affiliation{\JNU}

\begin{abstract}
We systematically investigate the light vector meson nonet using the
inverse problem approach to QCD sum rules.
With an additional subtraction in the deep Euclidean region, we
establish a dispersion relation between the subtracted spectral
density and the operator product expansion.
The spectral density is reconstructed in a Laguerre basis through
matrix inversion, subject to the positivity of the full spectrum.
By simultaneously reproducing the measured masses of the $\rho$,
$\omega$, $\phi$, and $K^*(892)$ mesons, we constrain the
strange-quark and four-quark condensates.
The magnitude of the strange-quark condensate is found to be
$85\%$--$100\%$ of that of the light-quark condensate.
The deviations of the four-quark condensates from vacuum saturation
exhibit a systematic hierarchy, increasing with the strange-quark
content.
We predict the decay constants to be $f_\rho = 200.9 \pm 0$,
$f_\omega = 205.4 \pm 0.1$, $f_\phi = 260.0 \pm 1.5$, and
$f_{K^*} = 231.4 \pm 2.4$~MeV, where the quoted variations reflect
the spread among the accepted solutions.
Comparisons with lattice QCD calculations and experimental
determinations provide an independent test of the reconstructed
spectra.
Our results demonstrate the applicability of the inverse problem
approach to multiple hadronic channels and provide constraints on
strange-quark condensates beyond the light-quark sector.

\end{abstract}
\maketitle
\flushbottom

\section{Introduction}
\label{sec:intro}

QCD sum rules connect short-distance quark and gluon dynamics to
hadronic observables by relating the operator product expansion
(OPE) of a current correlator to its dispersion representation,
in which the spectral density encodes the properties of hadronic
states~\cite{Shifman:1978bx,Reinders:1984sr}.
Despite their considerable success, conventional QCD sum rules are
subject to several intrinsic sources of uncertainty.
The hadronic spectral density is typically modeled by a
pole-plus-continuum ansatz, quark--hadron duality is assumed above an
effective continuum threshold, and an appropriate Borel window must
be identified.
These choices can make extracted masses and pole residues depend on the
spectral model and the selected window. 
Moreover, given the asymptotic nature of the OPE and its truncation
at a finite order, a direct reconstruction of the spectral density
must confront the inherent nonuniqueness and numerical instability
of recovering a function from a finite set of moments.
To alleviate these limitations, an alternative formulation of QCD
sum rules based on the inverse problem method was proposed
in Ref.~\cite{Li:2020ejs}.
In this formulation, the entire spectral density, encompassing both
resonance and continuum contributions, is treated as the unknown
function of an integral equation, with the OPE serving as the
theoretical input.
This approach enabled a simultaneous determination of the mass
and decay width of the $\rho$ meson.
The method was subsequently refined in Ref.~\cite{Li:2021gsx},
where an analytical construction of the spectral density was
developed in place of numerical fitting.
More recently, the formalism has been successfully extended to the
determination of light-baryon masses and the analysis of pole residual
contributions~\cite{Zeng:2026lightbaryon}.

The use of analyticity and dispersion relations to constrain hadronic
properties predates the development of QCD sum rules.
In the $S$-matrix bootstrap conjecture put forward by
Chew~\cite{Chew:1962mpd}, analyticity, unitarity, and crossing
symmetry are incorporated into a set of self-consistency conditions
from which the properties of strongly interacting particles are
expected to emerge.
Dispersion relations play a central role in this framework by
relating different sectors of the theory and thereby imposing
mutual consistency among them.
An early realization of this idea was presented in
Ref.~\cite{Zachariasen:1962pion}, where the $\rho$ meson was
treated as a self-consistent resonance in the pion system, and its
mass and width were determined using pion and $\omega$-meson
properties as inputs.
More recently, it has been demonstrated that a variety of meson
resonance poles, including the $\rho$ pole, can be extracted from
dispersion relations by exploiting analyticity together with
$\pi\pi$ scattering data~\cite{Pelaez:2025jrn}.
The present approach shares with the bootstrap philosophy the use
of analyticity as a dynamical constraint, but implements this
constraint within the inverse problem framework and is therefore
distinct from the scattering-amplitude bootstrap.

Over the past few years, the inverse problem method has undergone
further theoretical development
~\cite{Li:2023fim,Li:2023ncg,Li:2023yay,Li:2023dqi}
and has been applied to a broad range of problems in
nonperturbative QCD, including meson
mixing~\cite{Li:2020xrz,Li:2022jxc},
meson distribution amplitudes~\cite{Li:2022qul},
glueball masses~\cite{Li:2021gsx,Li:2024fko},
and baryon systems~\cite{Zeng:2026lightbaryon}.
In this work, we return to the meson sector and extend the previous
analysis of the $\rho$ meson to the entire light vector-meson
nonet, represented by the four independent flavor channels
$\rho$, $\omega$, $\phi$, and $K^*$.
Such an extension allows us both to examine the consistency of the
formalism across different flavor channels and to constrain the
non-perturbative inputs required for future investigations of more
complex hadronic systems.

The four channels provide complementary constraints on the
non-perturbative parameters entering the OPE.
While the light-quark condensate inputs are common to all four
channels, the contributions from strange-quark and mixed-flavor
four-quark condensates depend on the flavor content of the
interpolating currents.
Specifically, the $\rho$ channel primarily constrains the
light-quark sector, whereas the $\phi$ and $K^*$ channels probe
different combinations of strange-quark condensates.
The $\omega$ channel, in turn, provides a test of the effects of
the small isoscalar admixture
and of the sensitivity to
disconnected contributions.
A combined analysis of these channels thus offers a means of
constraining the flavor dependence of nonperturbative QCD
parameters within a common framework.

Several refinements to the previous formalism
~\cite{Li:2021gsx,Zeng:2026lightbaryon}
are introduced in the present work.
First, in deriving the dispersion relation that connects the
hadronic spectral density to the OPE, we introduce an additional
pole to suppress the contribution from the large circular contour
in the complex plane.
Second, we revise the treatment of the denominator of the integral
kernel, such that the additional requirement $|y|<|x|$ imposed in
the previous formulation can be relaxed by neglecting the
remainder term in the truncated expansion.
Furthermore, we fix the parameter $\alpha$ of the generalized
Laguerre basis to $\alpha=1$, in accordance with the known
low-energy behavior of the vector spectral density.

The numerical analysis involves six parameters to be determined:
the strange-to-light quark condensate ratio $r$, three parameters
$\kappa_q$, $\kappa_s$, and $\kappa_{qs}$ quantifying deviations
from the vacuum saturation approximation for four-quark condensates,
the scaling parameter $\Lambda$, and the maximum admissible matrix
dimension $N$ in the inversion procedure.
We first fix $\kappa_q$ at $2.6$, a slight adjustment from the
value adopted in previous
studies~\cite{Li:2021gsx,Zeng:2026lightbaryon},
and subsequently perform a grid scan over $r$.
The determination of the meson mass $m$, the scaling parameter
$\Lambda$, and the matrix dimension $N$ follows a procedure
similar to that employed in
Refs.~\cite{Li:2021gsx,Zeng:2026lightbaryon}.\footnote{
Compared with previous studies, we relax the constraints on
the reconstructed spectral density by requiring only its
nonnegativity.}
Unlike previous analyses focusing on individual channels,
the present study requires a consistent description of all four
flavor channels.
We therefore jointly constrain $\kappa_s$ and $\kappa_{qs}$ by
examining the mass plateaus across all four channels, rather than
determining the strange-sector parameters from a single channel.
The physical vector-meson masses serve as calibration targets
in this procedure.
Once the nonperturbative parameters are fixed, the vector-meson
decay constants can be extracted from the reconstructed spectral
densities without introducing any additional free parameters.
They therefore constitute genuine predictions of the formalism,
which we confront with lattice QCD calculations and
experimentally extracted values.

The analysis of the light vector meson nonet thus provides
both a systematic test of the inverse problem method and
constraints on the non-perturbative parameters in the strange
sector.
It also represents a step toward a hadronic bootstrap framework
in which a broader set of coupled self-consistency conditions
can be implemented within the inverse problem formulation of
QCD sum rules.

The remainder of this paper is organized as follows.
In Sec.~\ref{sec:Form}, we specify the interpolating currents and
their corresponding OPEs, derive the subtracted dispersion
relations, and describe the solution of the resulting integral
equations in terms of a finite set of moments.
In Sec.~\ref{sec:Num}, we present the numerical analysis, discuss
the calibration of the non-perturbative parameters, and compare
the extracted vector meson decay constants with independent
determinations.
Section~\ref{sec:discussion} is devoted to the discussion and
conclusions.

\section{Theoretical framework}
\label{sec:Form}

In the isospin limit, the light vector-meson nonet has four independent
flavor channels. We begin with four correlators constructed from the
corresponding interpolating currents. The operator-product expansion
(OPE), as used in conventional QCD sum rules, supplies the short-distance
input. Rather than invoking quark-hadron duality, we use the analyticity
of these correlators to study their spectral densities. We adopt an
inverse-problem method for this purpose.

\subsection{Vector currents and the operator-product expansion}

For a vector current $J_\mu^{(X)}$ in channel $X$, we define the vacuum
two-point correlator by
\begin{equation}
  \Pi_{\mu\nu}^{(X)}(q)
  \equiv i\int d^4x\,e^{iq\cdot x}
  \langle 0|\,T\{J_\mu^{(X)}(x)J_\nu^{(X)\dagger}(0)\}\,|0\rangle ,
  \qquad Q^2\equiv -q^2>0 ,
  \label{eq:correlator}
\end{equation}
where $T$ denotes time ordering and the expectation value is taken in the QCD
vacuum. Here $X$ labels the channels $\rho$, $\omega$, $\phi$, and $K^*$.
The correlator can be decomposed into transverse and longitudinal parts:
\begin{equation}
  \Pi_{\mu\nu}^{(X)}(q)
  =(q_\mu q_\nu-q^2g_{\mu\nu})\,\Pi_T^{(X)}(q^2)+ q_\mu q_\nu \Pi_L^{(X)}(q^2).
\end{equation}
The flavor-diagonal vector currents are conserved, so their longitudinal
amplitudes vanish up to contact terms. The flavor-changing $K^*$ current
is not conserved when the quark masses differ and can have a longitudinal
amplitude. We restrict the reconstruction to the transverse part and write
$\Pi^{(X)}\equiv\Pi_T^{(X)}$ below.

The interpolating currents are
\begin{equation}
J_\mu=\left\{\begin{array}{l l}
\frac{1}{\sqrt2}(\bar u\gamma_\mu u-\bar d\gamma_\mu d), & \rho^0\\
c_1\frac{1}{\sqrt2}(\bar u\gamma_\mu u+\bar d\gamma_\mu d)
   +c_2\,\bar s\gamma_\mu s, & \omega \\
  -c_2\frac{1}{\sqrt2}(\bar u\gamma_\mu u+\bar d\gamma_\mu d)
   +c_1\,\bar s\gamma_\mu s, & \phi \\
   \bar u\gamma_\mu s, & K^{*-}
\end{array}\right.
\label{eq:current}
\end{equation}
with $c_1=\cos\theta$ and $c_2=-\sin\theta$, where
$\theta\approx3.4^\circ$ is the small deviation from ideal mixing in the
quark basis~\cite{Kucukarslan:2006wk}. 
In the isospin limit
$m_u=m_d=m_q$, the calculation for $K^{*-}$ is identical to those for
$K^{*+}$, $K^{*0}$, and $\bar{K}^{*0}$, while the $\rho^0$ result is
common to $\rho^{\pm}$.

A general form of the OPE up to dimension six is
\begin{equation}
\begin{aligned}
  \Pi^{(X)}(q^2)
  &=\frac{1}{4\pi^2}\left(1+\frac{\alpha_s}{\pi}\right)
    \ln\frac{\mu^2}{-q^2}
    +\frac{\langle\alpha_sG^2\rangle}{12\pi(q^2)^2}
    \\
  &\quad+\frac{1}{(q^2)^2}
    \left(A_q\langle\bar qq\rangle+A_s\langle\bar ss\rangle\right)\\
  &\quad+\frac{32\pi\alpha_s}{9(q^2)^3} B_{qs}
    \langle\bar qq\rangle\langle\bar ss\rangle\\
  &\quad+\frac{224\pi\alpha_s}{81(q^2)^3}
    \left(C_q\langle\bar qq\rangle^2+
          C_s\langle\bar ss\rangle^2\right)
   +O(m_q^2, m_s^2),
\end{aligned}
\label{eq:general-OPE}
\end{equation}
The scalar function $\Pi^{(X)}$ is dimensionless in this convention.
At the retained order, the perturbative contribution is the logarithm,
and the power corrections have dimension-four and dimension-six
coefficients. The leading perturbative and gluon-condensate terms are
common to the four channels because the currents in Eq.~\eqref{eq:current}
have unit flavor normalization and quark-mass corrections to these terms
are neglected. We retain the terms linear in the quark masses that multiply
the quark condensates. The mixed quark--gluon condensate has zero coefficient
at the order considered here~\cite{Shifman:1978bx,Reinders:1984sr,Launer:1983ib,Colangelo:2000dp}.

We denote the light-quark condensate by $\langle\bar qq\rangle$, with
$\langle\bar qq\rangle=\langle\bar uu\rangle=\langle\bar dd\rangle$
in the isospin limit.
The ratio $r=\langle\bar ss\rangle/\langle\bar qq\rangle$ measures
the strange-to-light condensate ratio,
which is commonly chosen as
$r\simeq0.8$~\cite{Reinders:1984sr,Kim:2021xyp,Kim:2022gbl,Song:2018,Chen:2006,Ball:2006,Choe:1998,Chen:2007,Wang:2011}. 
We use $\kappa_q$, $\kappa_s$,
and $\kappa_{qs}$ as ratio parameters to characterize
the vacuum-saturated four-quark condensates proportional to $\langle\bar qq\rangle^2$,
$\langle\bar ss\rangle^2$, and
$\langle\bar qq\rangle\langle\bar ss\rangle$, respectively,
 i.e., $\langle (\bar qq)(\bar qq)\rangle\equiv
\kappa_q \langle \bar qq \rangle^2$,
$\langle (\bar qq)(\bar ss)\rangle\equiv
\kappa_{qs} \langle \bar qq \rangle \langle \bar ss \rangle$ and
$\langle (\bar ss)(\bar ss)\rangle\equiv
\kappa_s \langle \bar ss \rangle^2$.
These factors refer to the operator combinations entering the OPE
after the color and Dirac contractions have been taken.
It is known that exact vacuum saturation corresponds to
$\kappa_q=\kappa_s=\kappa_{qs}=1$, however, it is widely believed deviations exist and discussions of the value of $\kappa$ and of
factorization violation in various channels can be found in
Refs.~\cite{Chung:1984,Wang:1994,Narison:1995,Leinweber:1997,Klingl:1997kf,Narison:2009,Kim:2020zae,Kim:2021xyp,Kim:2022gbl}.

The OPE contributions can be organized by their operator content.
At the retained order they include the perturbative term, quark and gluon
condensates, and four-quark condensates. The mixed quark--gluon term has
zero coefficient here. Neglecting quark-mass corrections to the perturbative
and gluon terms makes those contributions flavor independent. The quark-
condensate terms for $\rho$, $\omega$, and $\phi$ have related forms, with
differences from their flavor compositions and mixing. ~\cite{Kim:2022gbl,Kim:2021xyp}
In the $K^*$ channel,
each quark condensate is multiplied by the mass of the other quark flavor.
For the four-quark terms, two diagram classes contribute. The SU(3) color identity
$    (T^a)_{ij}(T^a)_{lm}
    = \frac{1}{2}\left(
        \delta_{im}\delta_{lj}
        - \frac{1}{N_c}\delta_{ij}\delta_{lm}
      \right)$
implies that only a subset of the resulting contributions survives for the flavor-changing
$K^*$ current, whereas both diagram classes contribute for flavor-diagonal
currents. This gives different four-quark coefficients for $K^*$.
The $K^*$ OPE also contains products of condensates with different flavors;
our expressions agree with Ref.~\cite{Kim:2021xyp,Govaerts:1987,Chen:2006,Ball:2006,Song:2018,Shifman:1978by}. 
The channel-dependent
coefficients $A_q$, $A_s$, $B_{qs}$, $C_q$, and $C_s$ are listed in
Table~\ref{tab:OPE-coefficients}. In the ideal-mixing limit $c_2\to0$,
the $\rho$ and $\omega$ coefficients become degenerate.
For the OPE in-medium, we can refer to Refs.~\cite{Hatsuda:1991ez,Hatsuda:1992bv,Jin:1995,Klingl:1997kf,Leinweber:1997,Mallik:2001gv,Zschocke:2002,Kwon:2008vq,Gubler:2015,Kim:2017,Kim:2020phi}.

\begin{table}[t]
\caption{Channel-dependent coefficients in the OPE template
of Eq.~\eqref{eq:general-OPE}.}
\label{tab:OPE-coefficients}
\begin{ruledtabular}
\begin{tabular}{lccccc}
Channel & $A_q$ & $A_s$ & $B_{qs}$ & $C_q$ & $C_s$\\
\hline
$\rho$ & $2m_q$ & $0$ & $0$ & $\kappa_q$ & $0$ \\
$\omega$ & $2m_qc_1^2$ & $2m_sc_2^2$ & $0$
  & $\kappa_qc_1^2$ & $\kappa_sc_2^2$ \\
$\phi$ & $2m_qc_2^2$ & $2m_sc_1^2$ & $0$
  & $\kappa_qc_2^2$ & $\kappa_sc_1^2$ \\
$K^{*-}$ & $m_s$ & $m_q$ & $\kappa_{qs}$
  & $-\kappa_q/7$ & $-\kappa_s/7$ \\
\end{tabular}
\end{ruledtabular}
\end{table}

Using Eq.~\eqref{eq:general-OPE}, we write the OPE for each channel in the
compact form
\begin{equation}
\Pi(q^2)= D_0 \ln \frac{\mu^2}{-q^2} + \frac{D_2}{(q^2)^2}
+ \frac{D_3}{(q^2)^3}
\equiv \Pi^{\text{pert}}(q^2) +
 \frac{D_2}{(q^2)^2}
+ \frac{D_3}{(q^2)^3},
\label{eq:OPE}
\end{equation}
where
\begin{equation}
\begin{split}
& D_0 = \frac{1}{4\pi^2} \left(1+\frac{\alpha_s}{\pi}\right), \\
& D_2 = \frac{1}{12\pi} \langle \alpha_s G^2\rangle +A_q \langle \bar q q\rangle
+A_s \langle\bar ss\rangle \\
& D_3 = \frac{32\pi \alpha_s}{9} B_{qs} \langle \bar q q \rangle \langle \bar ss\rangle
+\frac{224\pi \alpha_s}{81} \left( C_q \langle \bar qq\rangle^2 + C_s \langle \bar ss\rangle^2
\right).
\end{split}
\end{equation}
The coefficient $D_0$ is dimensionless and common to all channels;
$D_2$ and $D_3$ have mass dimensions four and six and contain the
channel-dependent power corrections. In the isospin limit, isospin and
charge conjugation relate the four $K^*(892)$ charge states to the current
in Eq.~\eqref{eq:current}. The charged and neutral $\rho$ correlators
also agree when the currents are normalized as members of the same isovector
multiplet. Thus the four correlators represent the distinct flavor channels
considered here.

\subsection{Dispersion relation and continuum subtraction}

The correlator $\Pi(q^2)$ is analytic away from the physical cut on the
positive real axis. Because its perturbative part grows logarithmically,
its dispersion relation requires a subtraction. For a spacelike subtraction
point $q_0^2<0$, Cauchy's theorem gives
\begin{equation}
 \frac{\Pi(q^2)-\Pi(q_0^2)}{q^2-q_0^2}
 =\frac{1}{2\pi i}\oint ds\,
 \frac{\Pi(s)}{(s-q^2)(s-q_0^2)} .
\end{equation}
The discontinuity across the cut is
$2i\,\operatorname{Im}\Pi(s+i0)$. We define
$\rho(s)=\operatorname{Im}\Pi(s+i0)/\pi$ and
$\rho_{\rm pert}(s)=\operatorname{Im}\Pi^{\rm pert}(s+i0)/\pi$;
at the retained perturbative order, $\rho_{\rm pert}=D_0$.
After subtracting $\Pi^{\rm pert}$, we neglect the large-circle
contribution of the difference in the dispersive OPE approximation
\cite{Li:2020ejs,Li:2021gsx}. For large spacelike momentum, this gives
\begin{equation}
 \Pi(q^2)-\Pi^{\rm pert}(q^2)
 \simeq\lim_{R\to\infty}\int_0^R ds\,
         \frac{\rho(s)-\rho_{\rm pert}(s)}{s-q^2}.
\end{equation}
Keeping the power corrections in Eq.~\eqref{eq:OPE}, the corresponding
large-cutoff matching condition is
\begin{equation}
 \int_0^R ds\,\frac{\rho(s)}{s-q^2}
 \simeq \int_0^R ds\,\frac{\rho_{\rm pert}(s)}{s-q^2}
       +\frac{D_2}{(q^2)^2}+\frac{D_3}{(q^2)^3}.
\end{equation}
The difference between the two integrals is formed before taking
$R\to\infty$. This is an approximate matching based on the Euclidean OPE;
the low-energy timelike spectral density is the unknown to be reconstructed.

We introduce a smooth continuum background $B(s,\Lambda)$ and define
the subtracted spectral density by
\begin{equation}
\begin{split}
& B(s, \Lambda)\equiv D_0\left[1-e^{-(s/\Lambda)^\alpha}\right],\\
& \Delta\rho(s,\Lambda)=\rho(s)- B(s,\Lambda),
\end{split}
\label{eq:background}
\end{equation}
where $\Lambda>0$ has units of $\mathrm{GeV}^2$ and $\alpha>0$.
The subtracted background behaves as $D_0(s/\Lambda)^\alpha$ at low
$s$ and approaches $D_0$ at high $s$. The scale $\Lambda$ controls the
transition between these limits. The reconstruction restores the full
spectra by adding the same background. Substitution into the matching
condition gives
\begin{equation}
 \int_0^\infty ds\,\frac{\Delta\rho(s,\Lambda)}{s-q^2}
 =D_0\int_0^\infty ds\,\frac{e^{-(s/\Lambda)^\alpha}}{s-q^2}
       +\frac{D_2}{(q^2)^2}+\frac{D_3}{(q^2)^3},
\end{equation}
where the equality denotes matching within the retained OPE.
Introducing $x=q^2/\Lambda$ and $y=s/\Lambda$, and abbreviating
$\Delta\rho(\Lambda y,\Lambda)$ by $\Delta\rho(y)$, we obtain
\begin{equation}
 \int_0^\infty dy\,\frac{\Delta\rho(y)}{x-y}
 = D_0\int_0^\infty dy\,\frac{e^{-y^\alpha}}{x-y}
   -\frac{D_2}{\Lambda^2x^2}-\frac{D_3}{\Lambda^3x^3}.
 \label{eq:subtract}
\end{equation}
Our aim is to reconstruct the unknown spectral density through
$\Delta\rho$. For an isolated narrow state, the spectral density contains
a term of the form
\begin{equation}
\rho(s) = f_V^2 \delta(s-m_V^2),
\end{equation}
which motivates the usual definitions of the mass $m_V$ and decay constant
$f_V$. In this work, the reconstructed states need not be isolated narrow
poles; the peak-area prescription used to estimate $f_V$ is specified in
the numerical analysis.

\subsection{Analytic moment matrix and inverse reconstruction}

Equation~\eqref{eq:subtract} is a Fredholm equation of the first kind,
\begin{equation}
 \int_0^\infty dy\,\frac{\Delta\rho(y)}{x-y}=\omega(x),
 \label{eq:Fredholm}
\end{equation}
where $\omega(x)$ is the known input determined by the OPE in the
spacelike region.
We expand the subtracted spectral density in the finite Laguerre basis
\begin{equation}
 \Delta\rho(y)=y^\alpha e^{-y}\sum_{n=1}^N
          a_n L_{n-1}^{(\alpha)}(y).
 \label{eq:Laguerre}
\end{equation}
The weight ensures the assumed small-$y$ power and large-$y$ damping
at any finite order. We match the first $N$ terms of the large-spacelike-$|x|$
moment expansion,
\begin{equation}
 \omega(x)\sim\sum_{m=1}^N\frac{b_m}{x^m},\qquad
 \frac{1}{x-y}=\sum_{m=1}^N\frac{y^{m-1}}{x^m}
                     +\frac{y^N}{x^N(x-y)}.
\end{equation}
The finite geometric-series identity is exact for $x\ne0$ away from the
cut. For real $x<0$, its remainder is bounded in magnitude by
$y^N/|x|^{N+1}$. Because the basis functions are exponentially damped,
their moments are finite, and the matching is an asymptotic expansion as
$x\to-\infty$. It does not require $|y|<|x|$ throughout the integration domain.

The matrix elements can be integrated analytically, giving
\begin{equation}
 M\vec a=\vec b,\qquad
 M_{mn}=\int_0^\infty dy\,y^{m-1+\alpha}e^{-y}L_{n-1}^{(\alpha)}(y)
 =\begin{cases}
   (-1)^{n-1}\Gamma(m+\alpha)\dbinom{m-1}{n-1},&n\le m,\\[3pt]
   0,&n>m .
  \end{cases}
 \label{eq:imm}
\end{equation}
To reach this result, we have inserted Rodrigues' formula
$y^\alpha e^{-y}L_{n-1}^{(\alpha)}(y)
=(n-1)!^{-1}(d/dy)^{n-1}[e^{-y}y^{n-1+\alpha}]$.
The alternating sign is obtained via integrating by parts $n-1$ times.
The derivative of $y^{m-1}$ vanishes when $n>m$. Otherwise,
the remaining integral is $\Gamma(m+\alpha)$ multiplied by
the binomial coefficient. The endpoint terms vanish for the
parameters used here.

The matrix is lower triangular with nonzero diagonal entries, so the
finite system has a unique solution,
\begin{equation}
 \vec a=M^{-1}\vec b.
 \label{eq:inverse}
\end{equation}
The triangular form permits row scaling and binomial inversion. 
The existence of an inverse at finite $N$
does not ensure stability of the reconstructed spectrum: the alternating
sums can amplify errors in the input moments, especially at large $N$.

The exponential integral gives
$\int_0^\infty dy\,y^{m-1}e^{-y^\alpha}
 =\Gamma(m/\alpha)/\alpha$, obtained by setting $t=y^\alpha$.
Consequently,
\begin{equation}
 b_m=\underbrace{\frac{D_0}{\alpha}\Gamma\!\left(\frac m\alpha\right)}
                   _{\text{residual perturbative moment}}
       -\frac{D_2}{\Lambda^2}\delta_{m2}
       -\frac{D_3}{\Lambda^3}\delta_{m3}.
 \label{eq:b}
\end{equation}
The first term remains because the smooth prescription subtracts
$D_0[1-e^{-y^\alpha}]$ rather than the full perturbative constant $D_0$.
The residual term $D_0e^{-y^\alpha}$ therefore contributes to every moment,
including $b_1$ and all $b_m$ with $m\ge4$. This contribution is common
to all channels. The condensate terms modify only the second and third
moments and carry the channel dependence and explicit powers of $\Lambda$.
The $m=1$ term is the zeroth spectral moment; the matching gives
$\int_0^\infty dy\,\Delta\rho(y)=D_0\Gamma(1/\alpha)/\alpha$.

Combining Eqs.~\eqref{eq:inverse} and~\eqref{eq:b} and applying the
inverse gives the expansion coefficients in the Laguerre basis:
\begin{equation}
 a_n=\sum_{m=1}^{n}(-1)^{m-1}\binom{n-1}{m-1}
          \frac{b_m}{\Gamma(m+\alpha)} .
 \label{eq:a}
\end{equation}
The alternating sums can suffer strong cancellations and amplify small
changes in the moments, especially at large $N$, reflecting the ill-posed
nature of the inverse problem.
In addition to this instability, the three parameters $\alpha$, $\Lambda$,
and $N$ affect the coefficients $a_n$ and therefore the shapes of the
inferred peaks. 
At small $s$, both the Laguerre expansion for $\Delta\rho$ and the
background behave as $s^\alpha$, so the reconstructed spectrum has this
low-energy power as well. The known low-energy behavior $\rho(s)\sim s$
therefore motivates setting $\alpha=1$~\cite{Kwon:2008vq,Li:2021gsx}.
We select the matrix dimension $N$ by requiring the reconstructed full
spectrum, obtained by adding $D_0[1-e^{-y^\alpha}]$ to $\Delta\rho$,
to remain positive.

\section{Numerical analysis}
\label{sec:Num}

\subsection{Inputs, positivity and observables}

We use the vacuum condensates $\langle\bar qq\rangle$ and
$\langle\alpha_sG^2\rangle$, together with the light-quark mass and
strong coupling, as fixed inputs~\cite{Li:2021gsx,Zeng:2026lightbaryon}:
\begin{equation}
 \langle\bar qq\rangle=(-0.215\ \mathrm{GeV})^3,\qquad
 \langle\alpha_sG^2\rangle=0.028\ \mathrm{GeV}^4,\qquad
 m_q=0.007\ \mathrm{GeV},\qquad
 \alpha_s=0.5 .
 \label{eq:fixed-numerical-input}
\end{equation}
We set the strange-quark mass to $m_s=0.125\,\mathrm{GeV}$,
the
$\overline{\mathrm{MS}}$ running mass at $\mu=1\,\mathrm{GeV}$. This is
consistent with the PDG value $\bar m_s(2\,\mathrm{GeV})=92.9\pm0.7$ MeV
evolved to $1\,\mathrm{GeV}$ and with the QCD sum-rule determination
$\bar m_s(1\,\mathrm{GeV})=125$--$160$ MeV~\cite{ParticleDataGroup:2026mpi,Colangelo:1997,Kim:2021xyp,Gasser:1982}.  
 The model
inputs include the condensate ratio $r=\langle\bar ss\rangle/\langle\bar qq\rangle$
and the three four-quark parameters $\kappa_q$, $\kappa_s$, and
$\kappa_{qs}$, which characterize deviations from vacuum saturation.
In the calibration below, we fix $\kappa_q=2.6$ and scan $r$, $\kappa_s$,
and $\kappa_{qs}$.
Using the OPE coefficients in Table~\ref{tab:OPE-coefficients}, we
express the coefficients entering Eq.~\eqref{eq:b} in terms of the
light-quark condensate:
\begin{align}
 D_0 &= \frac{1}{4\pi^2}\left(1+\frac{\alpha_s}{\pi}\right),\nonumber\\
 D_2 &= \frac{\langle\alpha_sG^2\rangle}{12\pi}
      +(A_q+A_s r)\langle\bar qq\rangle,\nonumber\\
 D_3 &= \frac{224\pi\alpha_s}{81}
 \left(\frac{9}{7}B_{qs}r+C_q+C_s r^2\right)\langle\bar qq\rangle^2 .
 \label{eq:effective-ope}
\end{align}
The $\rho$ channel constrains $\kappa_q$ independently of $r$. The
strange squared-condensate contribution depends on $\kappa_s r^2$, and
the mixed contribution depends on $\kappa_{qs}r$. These combinations
allow correlated changes of the inputs when the same masses are fitted.

In the practical calculation of the moments in Eq.~\eqref{eq:a}, we
evaluate the alternating Laguerre sum in extended precision before
forming the spectrum. At each sampled $\Lambda$, we select the largest
order $N\leq80$ for which the full spectrum,
$\rho=\Delta\rho+D_0[1-\exp(-(s/\Lambda)^\alpha)]$,
remains positive throughout $0<s\leq10\,\mathrm{GeV}^2$. The mass estimator is
$m_V=\sqrt{s_{\rm pk}}$, where $s_{\rm pk}$ is the first positive local
maximum of $\Delta\rho$. Repeating this procedure over $\Lambda$ gives
a mass curve; a stable mass is identified by a plateau in that curve.

For calibration, we define a stability window as a contiguous interval of
width $0.40\,\mathrm{GeV}^2$ over which the sampled peak masses span at
most 5 MeV. We evaluate the mass and both spectra at the window midpoint
$\Lambda_\star$. The mass range within a window is a stability diagnostic,
not a statistical uncertainty. We use the PDG masses of $\rho^0$, $\omega$,
$\phi$, and neutral $K^*(892)$ as calibration targets
\cite{ParticleDataGroup:2026mpi}. The current in Eq.~\eqref{eq:current}
represents the charged $K^*$ channel, which is related by isospin to the
neutral channel in this calculation. We use the neutral-mass target,
895.56 MeV; the charged hadroproduction average is $891.88\pm0.23$ MeV.
Since the calculation does not resolve the charge splitting, using the
neutral target is an explicit calibration choice, not a prediction of
that splitting.

For an isolated narrow state, the decay constant defined in
$\langle0|J_\mu^{(V)}|V\rangle=m_V f_V\epsilon_\mu$, 
corresponds to a contribution $f_V^2\delta(s-m_V^2)$ to the spectral
density $\rho(s)$. For the reconstructed spectrum, which need not describe
an isolated narrow pole, we instead estimate the coupling from the first
positive peak of the subtracted spectrum:
\begin{equation}
 f_{V,\mathrm{pk}}^2=\int_{s_L}^{s_R}\!ds\,
                      \Delta\rho_V(s,\Lambda_\star).
 \label{eq:peak-decay-constant}
\end{equation}
The lower limit is the last zero before the peak, including the origin
when the positive region starts there. The upper limit is the first zero
or local minimum after the peak, whichever comes first. This prescription
prevents a positive trough from joining the integral to the next peak.

\begin{figure}[htbp]
\centering
\includegraphics[width=0.98\linewidth]{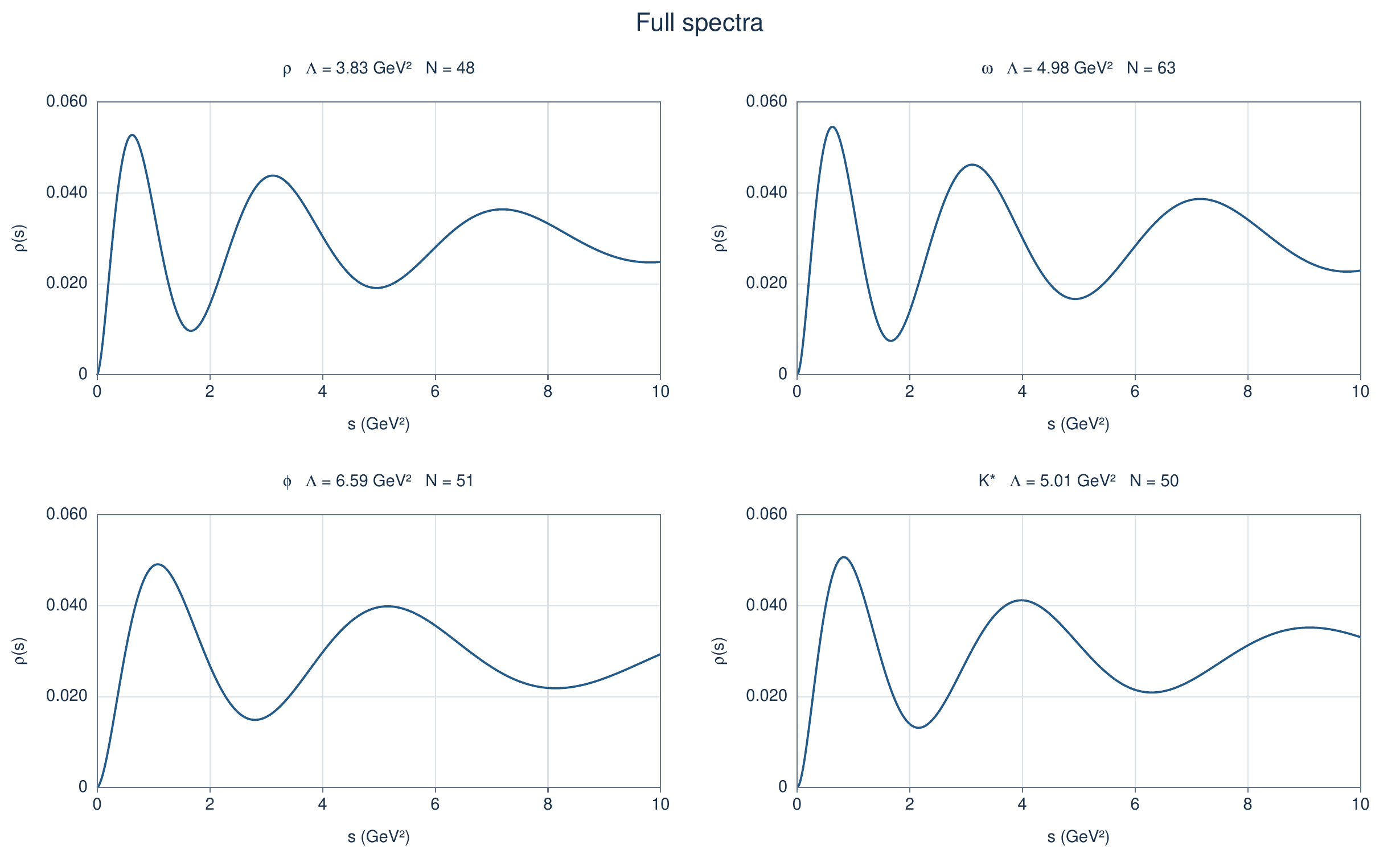}
\caption{Full spectra at the selected midpoint scales for $r=0.9$ and
$\kappa_q=2.6$.}
\label{fig:full-sp}
\end{figure}

\begin{figure}[htbp]
\centering
\includegraphics[width=0.98\linewidth]{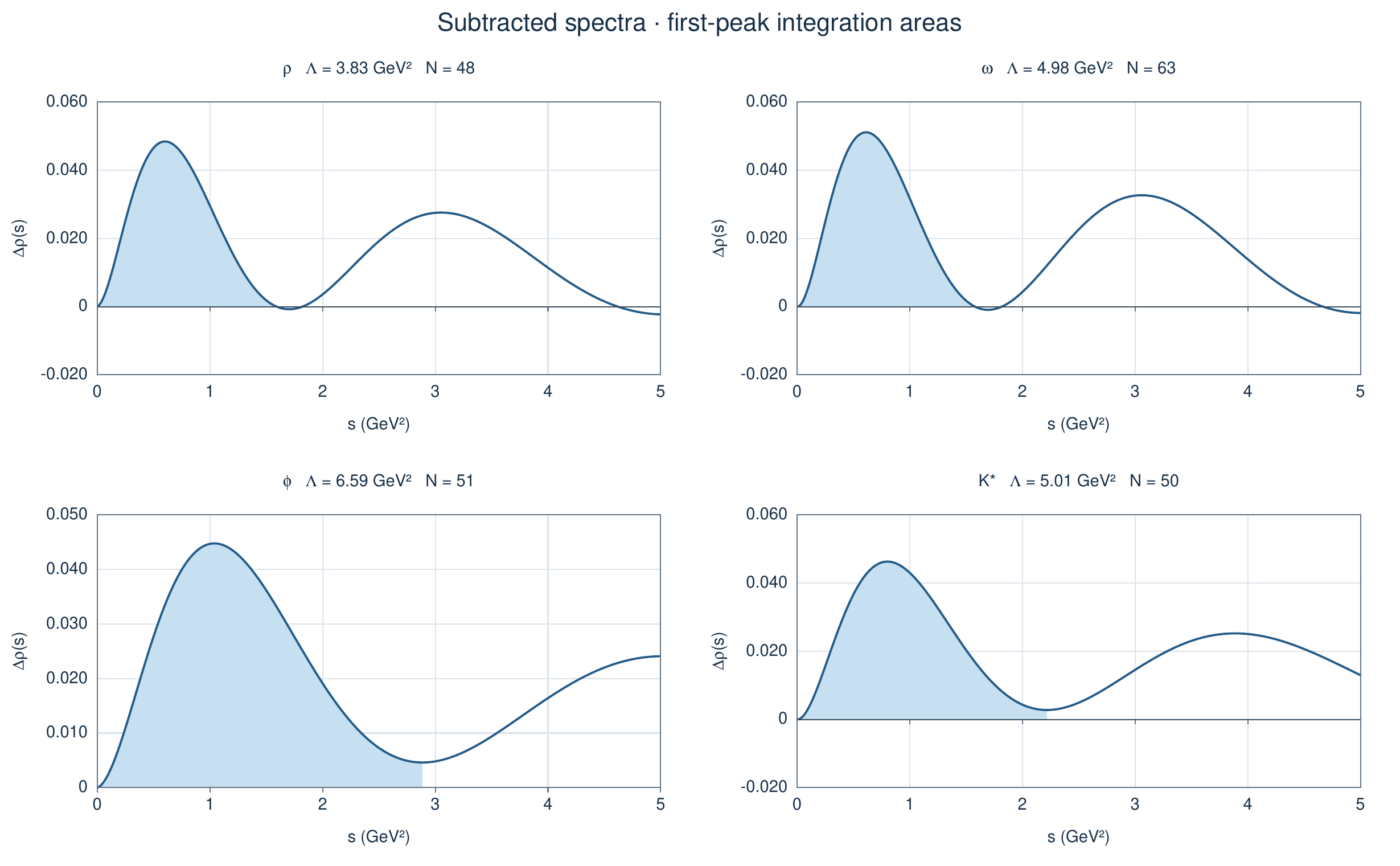}
\caption{Subtracted spectra for the accepted $r=0.9$ solution. Shading
marks the first-peak integration domains used for the decay constants.}
\label{fig:abs-sp}
\end{figure}

\begin{figure}[htbp]
\centering
\includegraphics[width=0.98\linewidth]{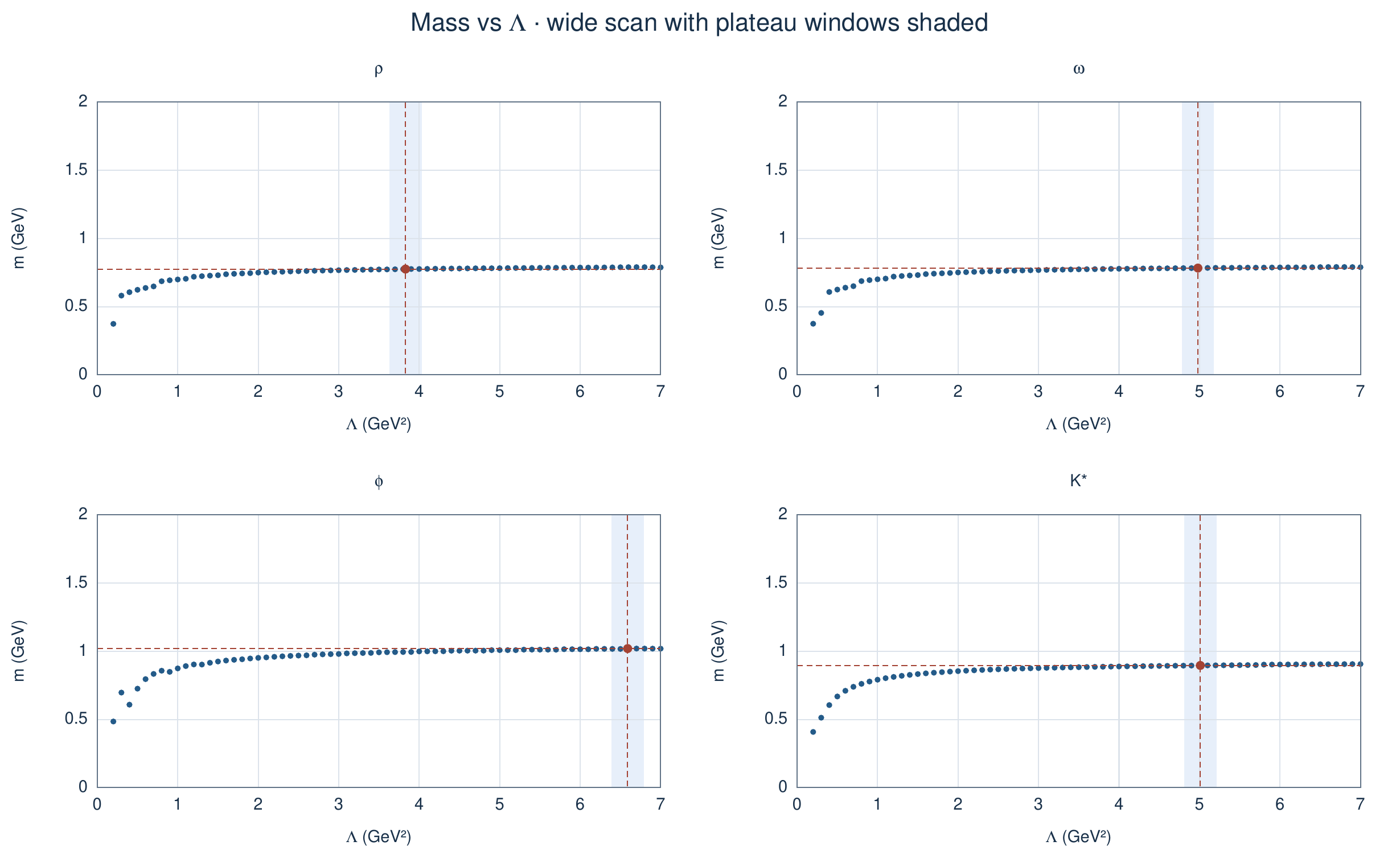}
\caption{Full $m_X(\Lambda)$ scans for the accepted direct-grid solution
at $r=0.9$. Shaded intervals mark the selected stable plateaus.}
\label{fig:mass}
\end{figure}

Figures~\ref{fig:full-sp}--\ref{fig:mass} illustrate this procedure for
$r=0.9$. The full and subtracted spectra are shown at the corresponding
plateau midpoints. Positivity is tested on the full spectra; the first
positive peak of $\Delta\rho$ defines the mass estimator, and the shaded
first-lobe area defines $f_{X,\rm pk}^2$. The peak areas are evaluated
after selecting the mass plateaus and do not enter the mass objective.
Figure~\ref{fig:mass} shows the four $m_X(\Lambda)$ curves and the selected
plateau windows.

\subsection{Four-channel calibration at fixed $\kappa_q$}
\label{sec:subtraction-tests}

We fix $\kappa_q=2.6$ to satisfy the $\rho$-mass condition and search
$2<\kappa_s,\kappa_{qs}<6$ using a scale-first procedure.
This choice is also consistent with the $\rho$-channel determination
$\kappa_\rho=2.60(1.17)$ of Ref.~\cite{Kim:2021xyp}. 
For each
parameter pair and channel, the program scans the full interval
$0.4\leq\Lambda\leq7.0\,\mathrm{GeV}^2$. At every sampled $\Lambda$,
it first selects the largest $N\leq80$ for which the full spectrum is
positive on the continuous interval $0<s\leq10\,\mathrm{GeV}^2$; it then
finds the first positive local maximum of $\Delta\rho$ and computes
$m_X(\Lambda)$. The resulting four mass curves are searched for
contiguous $0.40\,\mathrm{GeV}^2$ windows with mass range no larger than
5 MeV.

The direct parameter search begins with the coarse grid
$\kappa_s,\kappa_{qs}\in\{2.5,3.5,4.5,5.5\}$. Around the best coarse-grid
point for each $r$, the program scans a local grid with spacing 0.25 and
radius 0.5 in each parameter. Each parameter pair receives four full
$\Lambda$ scans.
For each channel, we retain the qualifying
plateau whose midpoint mass is closest to the corresponding PDG target.
We rank the parameter pairs using
\begin{equation}
  \chi_m^2=\sum_{X\in\{\rho,\omega,\phi,K^*\}}
  \left[\frac{m_X(\Lambda_{X,*})-m_X^{\rm PDG}}{1\,\mathrm{MeV}}\right]^2,
  \label{eq:mass-objective}
\end{equation}
with ties broken by the smaller maximum absolute residual and then by the
smaller $\kappa_s^2+\kappa_{qs}^2$. This dimensionless score is a ranking
criterion normalized to 1 MeV, not a statistical $\chi^2$ with experimental
or theoretical uncertainties. The two leading local candidates are
rescanned over the full $\Lambda$ interval at 0.01\,GeV$^2$ spacing before
being retained. This reports a grid minimum at the stated resolutions,
not a continuous-parameter global minimum.

The retained solutions are listed in Tables~\ref{tab:numerical-inputs}
and~\ref{tab:vector-results}. The direct scans find four-channel
mass-compatible platforms for $r=1,0.95,0.9,$ and $0.85$. For $r=0.8$,
$0.7$, and $0.6$, the best locally refined grid points have maximum
absolute mass residuals of about 12.0, 56.9, and 109.2 MeV, respectively,
so they fail the four-mass requirement. These outcomes apply to the
stated coarse grid, local refinement, and scale domain.
The ordering $\kappa_q<\kappa_{qs}<\kappa_s$ holds for the retained
solutions at $r=0.90$ and $0.85$. At $r=1.00$ and $0.95$, the fitted
$\kappa_{qs}$ values are slightly below the fixed $\kappa_q=2.6$.

For each accepted $r\in\{1,0.95,0.9,0.85\}$, we compute
$f_{X,\rm pk}(r)$ from Eq.~\eqref{eq:peak-decay-constant} at that
channel's selected midpoint and with that row's parameters in
Table~\ref{tab:numerical-inputs}, giving
\begin{equation}
  f_{X,\rm pk}=\frac{f_{X,\max}+f_{X,\min}}{2}
  \;\pm\;
  \frac{f_{X,\max}-f_{X,\min}}{2},
  \qquad X=\rho,\omega,\phi,K^*.
  \label{eq:decay-selection-envelope}
\end{equation}
Combining the four retained $r$ solutions gives the following envelope
estimates:
\begin{align}
  f_{\rho,\rm pk}&=(200.853\pm0.000)\,\mathrm{MeV},\nonumber\\
  f_{\omega,\rm pk}&=(205.364\pm0.100)\,\mathrm{MeV},\nonumber\\
  f_{\phi,\rm pk}&=(259.991\pm1.483)\,\mathrm{MeV},\nonumber\\
  f_{K^*,\rm pk}&=(231.414\pm2.397)\,\mathrm{MeV}.
  \label{eq:decay-selection-values}
\end{align}
These half-ranges describe only the spread among the retained $r$-grid
solutions. They are not statistical errors and do not include OPE-input,
truncation, or resonance-definition uncertainties.

\begin{table}[t]
\centering
\caption{Direct-grid parameter solutions at $\alpha=1$ and fixed
$\kappa_q=2.6$.}
\label{tab:numerical-inputs}
\begin{ruledtabular}
\begin{tabular}{crrr}
$r$ & $\kappa_q$ & $\kappa_s$ & $\kappa_{qs}$ \\
\midrule
1.00 & 2.600 & 3.00 & 2.30 \\
0.95 & 2.600 & 3.75 & 2.55 \\
0.90 & 2.600 & 4.25 & 2.80 \\
0.85 & 2.600 & 5.50 & 3.00 \\
\end{tabular}
\end{ruledtabular}
\end{table}

\begin{table}[t]
\centering
\caption{Selected plateau windows, positivity-selected orders, midpoint
masses, mass ranges, and peak-area decay constants. All windows have width
$0.40\,\mathrm{GeV}^2$.}
\label{tab:vector-results}
\begin{ruledtabular}
\begin{tabular}{cclrrrr}
$r$ & Channel & Window ($\mathrm{GeV}^2$) & $N$ & $m_X$ (MeV)
& $\Delta m_{\rm win}$ (MeV) & $f_{X,\rm pk}$ (MeV) \\
\midrule
1.00 & $\rho$ & [3.63,4.03] & 48 & 775.286 & 3.120 & 200.85 \\
& $\omega$ & [4.78,5.18] & 63 & 782.654 & 2.220 & 205.27 \\
& $\phi$ & [5.81,6.21] & 47 & 1020.038 & 4.971 & 258.51 \\
& $K^*$ & [6.36,6.76] & 66 & 895.511 & 3.302 & 233.81 \\
\midrule
0.95 & $\rho$ & [3.63,4.03] & 48 & 775.286 & 3.120 & 200.85 \\
& $\omega$ & [4.72,5.12] & 62 & 782.654 & 2.487 & 205.26 \\
& $\phi$ & [5.97,6.37] & 48 & 1021.515 & 4.735 & 259.51 \\
& $K^*$ & [5.75,6.15] & 60 & 895.577 & 3.585 & 231.82 \\
\midrule
0.90 & $\rho$ & [3.63,4.03] & 48 & 775.286 & 3.120 & 200.85 \\
& $\omega$ & [4.78,5.18] & 63 & 782.652 & 2.220 & 205.27 \\
& $\phi$ & [6.39,6.79] & 51 & 1019.430 & 4.150 & 261.47 \\
& $K^*$ & [4.81,5.21] & 50 & 895.542 & 4.349 & 229.02 \\
\midrule
0.85 & $\rho$ & [3.63,4.03] & 48 & 775.286 & 3.120 & 200.85 \\
& $\omega$ & [4.61,5.01] & 60 & 782.649 & 2.305 & 205.46 \\
& $\phi$ & [6.22,6.62] & 50 & 1019.410 & 4.417 & 260.03 \\
& $K^*$ & [5.10,5.50] & 53 & 895.562 & 3.854 & 230.10 \\
\end{tabular}
\end{ruledtabular}
\end{table}

\subsection{Comparison of vector decay constants}
\label{sec:decay-comparison}

The calibrated masses and the decay constants extracted from peak areas
probe different aspects of the reconstruction. Because the masses enter
the parameter search, the decay constants are predictions within the
chosen scan and peak-area prescription. Table~\ref{tab:decay-comparison}
compares them with lattice and rate-based benchmarks, accounting for
current normalization where needed.

For the $\rho$, the near-physical-point lattice spectral reconstruction of
Ref.~\cite{Wang:2026rratio} gives $143.3(1.3)(5.7)$ MeV in the
normalization used in its Eq.~(14). The isovector electromagnetic current
is $J_\mu^{(\rho)}/\sqrt{2}$ for our current in
Eq.~\eqref{eq:current}. Equivalently, the narrow-state relation
$R_{I=1}(s)=6\pi^2 f_\rho^2\delta(s-m_\rho^2)$ gives
$\int d\sqrt{s}\,R_{I=1}=3\pi^2 f_\rho^2/m_\rho$.
With our current normalization, the lattice value is multiplied by
$\sqrt{2}$ for comparison, giving $202.7(1.8)(8.1)$ MeV. This value uses
a finite energy-window definition; the second uncertainty is the estimated
finite-volume systematic.
The earlier physical-pion-mass lattice estimate for the $q\bar q$
component, $208.5(5.5)(0.9)$ MeV~\cite{Sun:2015rho}, provides an
additional comparison with a different treatment of the resonance. Our
$\rho$ peak-area values are about $200$ MeV across the four retained
calibrations and are close to both lattice scales.

For the $\phi$, the physical-pion-mass, connected-strange calculation
gives $241(9)$ MeV~\cite{Chen:2020phi}, while the continuum-extrapolated
highly improved staggered quark (HISQ) calculation gives $238(3)$ MeV~\cite{Chakraborty:2017phi}. 
The calibrated values $258.51$--$261.47$ MeV exceed these central values by
about $7$--$10\%$. The lattice matrix element is predominantly strange,
and the small light admixture in our current and the treatment of
disconnected contractions limit a precision comparison. The excess persists across the four calibrated condensate ratios.

\begin{table}[t]
\centering
\caption{First-peak decay constants in MeV. The selection envelope is
defined in Eq.~\eqref{eq:decay-selection-envelope}.}
\label{tab:decay-comparison}
\small
\begin{ruledtabular}
\begin{tabular}{lrrrrll}
Channel & $r=1.0$ & $r=0.95$ & $r=0.9$ & $r=0.85$ & Selection envelope & External $f_V$ \\
\midrule
$\rho$ & 200.85 & 200.85 & 200.85 & 200.85 & $200.853(0.000)$ & \parbox[t]{5.2cm}{$202.7(1.8)(8.1)$, lattice~\cite{Wang:2026rratio}; $208.5(5.5)(0.9)$, lattice~\cite{Sun:2015rho}} \\
$\omega$ & 205.27 & 205.26 & 205.27 & 205.46 & $205.364(0.100)$ & \parbox[t]{5.2cm}{$186.3(2.8)$, $e^+e^-$ width with mixing~\cite{ParticleDataGroup:2026mpi}; \\$201.5(3.0)$, ideal-mixing conversion} \\
$\phi$ & 258.51 & 259.51 & 261.47 & 260.03 & $259.991(1.483)$ & \parbox[t]{5.2cm}{$227(2)$, $e^+e^-$ width~\cite{ParticleDataGroup:2026mpi};\\ 
$241(9)$, lattice~\cite{Chen:2020phi}; \\
$238(3)$, lattice~\cite{Chakraborty:2017phi}} \\
$K^*$ & 233.81 & 231.82 & 229.02 & 230.10 & $231.414(2.397)$ & \parbox[t]{5.2cm}{$206(6)$, $\tau$ rate~\cite{ParticleDataGroup:2026mpi};\\ $240(18)$, lattice~\cite{Dimopoulos:2011kstar}} \\
\end{tabular}
\end{ruledtabular}
\end{table}

For the $\omega$, we use the measured electronic partial width, obtained
from $\Gamma_\omega=8.68(13)$ MeV and
$\mathcal B(\omega\to e^+e^-)=7.41(19)\times10^{-5}$
\cite{ParticleDataGroup:2026mpi}. At leading electromagnetic order,
\begin{equation}
 \Gamma(\omega\to e^+e^-)
 = \frac{4\pi\alpha_{\rm em}^2}{3m_\omega}\,
       \big|Q_\omega f_\omega\big|^2,
 \qquad Q_\omega=\frac{c_1}{3\sqrt{2}}-\frac{c_2}{3} .
 \label{eq:omega-electronic-width}
\end{equation}
Here $Q_\omega$ uses the same mixing angle as
Eq.~\eqref{eq:current} and assumes that the light and strange current
matrix elements are aligned with the $\omega$ flavor vector.
With $\alpha_{\rm em}=1/137.036$, the measured width directly fixes
$|Q_\omega f_\omega|=47.5(0.7)$ MeV. Dividing by the mixed charge gives
$186.3(2.8)$ MeV, with the mixing angle held fixed in the error
propagation. The ideal-mixing conversion instead gives $201.5(3.0)$
MeV. Our peak-area results are about $10\%$ higher than the mixed
benchmark, while the difference is smaller with the
ideal-mixing convention. This sensitivity matters because the measured
width fixes an electromagnetic combination, while the calculation uses
the flavor current.

The charged $K^*$ reference is obtained from the measured
$\mathcal B(\tau^-\to K^{*-}\nu_\tau)=1.20(7)\%$
\cite{ParticleDataGroup:2026mpi}. Treating the resonance as a
narrow vector state, the tree-level conversion is
\begin{equation}
 \Gamma(\tau\to K^*\nu_\tau)
 =\frac{G_F^2|V_{us}|^2 f_{K^*}^2 m_\tau^3}{16\pi}
    (1-x)^2(1+2x),\qquad x=\frac{m_{K^*}^2}{m_\tau^2}.
 \label{eq:kstar-tau-width}
\end{equation}
Using $m_\tau=1776.93$ MeV, $\tau_\tau=290.3$ fs,
$m_{K^*}=895.5$ MeV for the $\tau$ channel, and $|V_{us}|=0.224$ gives
about $206(6)$ MeV. The error is dominated by the branching fraction;
the estimate does not propagate a line-shape or radiative-correction
uncertainty. A two-sea-flavor, partially quenched lattice calculation
found $240(18)$ MeV~\cite{Dimopoulos:2011kstar}. The four calibrated
$K^*$ estimates, between $229.02$ and $233.81$ MeV, lie between these benchmarks. The recent
physical-point $K\pi$ lattice scattering analysis
\cite{Boyle:2024vectors} resolves the pole and width, but those
observables alone cannot replace a determination of the vector-current
coupling.

Across the four calibrated condensate ratios, the peak-area estimates
change little. The $\rho$ comparison is the most consistent, the $\phi$
values remain above the lattice central values, and interpretation of
the $\omega$ and $K^*$ differences depends on the mixing and resonance
prescriptions. These comparisons test the spectral normalization
independently of the mass targets, but do not constitute a fit with a
quantified theory covariance.

\section{Discussion and conclusions}
\label{sec:discussion}

Dispersion relations connect high- and low-energy descriptions in QCD,
and the inverse problem method uses known short-distance inputs to reconstruct
unknown non-perturbative spectral information. In this work, we apply this method
to the light vector-meson nonet, testing its extension across four flavor channels
and constraining inputs, including the strange-quark condensate, for future studies.

We use the vector-current correlator and take its spectral density to be the
unknown non-perturbative quantity, with the OPE from QCD sum rules as input.
At the dimension-six level considered here, the vector-meson OPE includes
perturbative, two-quark, gluon, and four-quark contributions, but no quark-gluon
condensate contribution.
We reconstruct the transverse spectra of the four independent light-vector
channels using the OPE through dimension six. The parameters studied include
the strange-quark condensate ratio $r$ and the four-quark parameters
$\kappa_s$ and $\kappa_{qs}$, which encode deviations from vacuum saturation
for the corresponding condensate terms. We fix the light-quark parameter
$\kappa_q=2.6$ in the calibration.

We search for parameter sets that accommodate the four calibration masses
and then evaluate the corresponding decay constants. At each sampled scale,
the positivity condition on the full spectrum selects the largest allowed
moment order $N$. The direct scale-first grid search finds four-channel
mass-compatible solutions at the tested values $r=1,0.95,0.9,$ and $0.85$.
These solutions are conditional on the stated $\kappa$ grids, local refinement,
scale interval, and sampling resolutions.
%
For each tested pair
$(\kappa_s,\kappa_{qs})$, and independently in each channel, it scans
$\Lambda$ across the full interval. At every sampled point it first
chooses the largest $N$ that keeps the full spectrum positive over the
continuous $s$ interval, then locates the first positive maximum of
$\Delta\rho$ and calculates the mass. The four resulting mass curves are
searched for stable windows, and only parameter pairs with a qualifying
window in every channel enter the joint PDG-residual ranking. 
We report the grid minima at these stated resolutions; they are not established
as continuous-parameter or global minima.

Across the retained solutions, $\kappa_s$ increases as $r$ decreases,
consistent with its correlated appearance through $\kappa_s r^2$. The
four channels constrain different light, strange, and mixed combinations,
but the fitted pairs remain dependent on the allowed parameter grid,
plateau selection, and integer order changes. The $\omega$ channel also
retains sensitivity to its small flavor admixture and to disconnected
contributions, which are not separated in this calculation\Vfiveedit{~\cite{Kim:2021xyp,Kim:2022gbl}}. The ordering
$\kappa_q<\kappa_{qs}<\kappa_s$ holds for the accepted grid solutions at
$r=0.90$ and $0.85$; it does not hold for the $r=1.00$ and $0.95$ rows.

The first-peak areas, evaluated after the mass fits, give the decay-constant
estimates
$f_{\rho,\rm pk}=(200.853\pm0.000)$ MeV,
$f_{\omega,\rm pk}=(205.364\pm0.100)$ MeV,
$f_{\phi,\rm pk}=(259.991\pm1.483)$ MeV, and
$f_{K^*,\rm pk}=(231.414\pm2.397)$ MeV. The quoted half-ranges summarize
variation across the four accepted $r$ solutions only; they are not statistical
uncertainties. The $\rho$ result
is close to lattice determinations after current normalization. The
$\phi$ result remains above connected-strange lattice benchmarks, while
the $K^*$ estimate lies between the cited rate and lattice values. These
comparisons probe spectral strength beyond the mass calibration, though
peak-area couplings, finite-window lattice strengths, narrow-width rate
extractions, and complex-pole residues need not agree for broad or
overlapping states.

This work tests a dispersive inverse reconstruction across a flavor
multiplet and constrains strange-quark non-perturbative inputs under an
explicit scan protocol. It provides a step toward hadron-bootstrap analyses
with coupled constraints across channels. Extending the method to other
hadron systems and exploring inverse-problem approaches beyond the inverse
matrix method are natural directions for further work.

\acknowledgments
We are grateful to Prof. Hsiang-nan Li for valuable discussions.
This research was supported in part by the
 National Natural
Science Foundation of China under Grant Nos. 12475095 and U1932104,
as well as the Guangdong Provincial Key Laboratory Project  under No. 
2026B1212020007.



\bibliographystyle{apsrev4-2}
\bibliography{reference}

\end{document}